\newif\ifapsclass
\IfFileExists{revtex4-2.cls}{\apsclasstrue\documentclass[aps,prl,reprint,superscriptaddress]{revtex4-2}}{\apsclassfalse\documentclass[10pt,letterpaper,twocolumn]{article}}
\ifapsclass\else
\usepackage[margin=0.76in,columnsep=0.23in]{geometry}
\newcommand{\affiliation}[1]{}
\fi
\usepackage{amsmath,amssymb,graphicx}
\usepackage[colorlinks=true,allcolors=blue]{hyperref}
\graphicspath{{figures/}}
\newcommand{\dd}{\mathrm{d}}
\newcommand{\Tr}{\operatorname{Tr}}
\newcommand{\pp}{\,\mathrm{pp}}
\newcommand{\papertitle}{Autonomous Temporal Selectivity of Correlated Phonon Reservoirs in Excitation Transport}
\newcommand{\paperabstract}{Stationary correlated phonon reservoirs can select alternating intervals of enhanced and suppressed excitation capture without timed control. We derive an initial suppression law proportional to $t^5$ and a finite-window response governed by the memory projected onto the electronic differential force. An explicit damped-oscillator graph links this memory to collective-mode lifetimes and their coupling visibility: transient phase locking is neither necessary nor sufficient for temporal selectivity. A reduced hierarchy predicts both signs with balanced accuracies of 96.2\%, 97.1\% and 96.7\% on three separately validated parameter sets. Matched non-Gaussian preparations on the same graph exhibit opposite phase-dependent corrections, strongly suppressed when the nearly symmetric mode outlives the antisymmetric one. Initial entanglement is therefore not required, and higher-order quantum coherence provides a conditional correction rather than the primary selection mechanism.}
\begin{document}
\title{\papertitle}
\author{Adriano Macarone-Palmieri}
\affiliation{Independent Researcher}
\date{\today}
\ifapsclass
\begin{abstract}\paperabstract\end{abstract}
\maketitle
\else
\twocolumn[{\begin{center}\Large\bfseries \papertitle\par\vspace{5pt}\normalfont\large Adriano Macarone Palmieri\par\small Affiliation to be confirmed\end{center}\vspace{2pt}\begin{minipage}{0.96\textwidth}\small \textbf{Abstract.} \paperabstract\end{minipage}\vspace{13pt}}]
\fi

\textit{Introduction.---}The Fenna--Matthews--Olson (FMO) complex of green sulfur bacteria is a paradigmatic pigment--protein assembly that transfers excitation energy from a light-harvesting antenna towards the photosynthetic reaction centre \cite{Adolphs2006}. Its pigments and their electronic couplings can be represented as the nodes and weighted edges of a transport graph \cite{Chin2010,graph_molecular_dynamics_2019,graph_molecular_dynamics_2024}. The surrounding protein provides a vibrational environment, or phonon bath, whose fluctuations modify the pigment energies. Reduced electronic models, open-system methods and atomistic simulations have explored this coupled dynamics \cite{AdrianoMP-thesis,tedopa-PRL,quantumMarkovEquation-FMO,Atomistic_studz_Shim_Aspuru_FMO,molecular_dynamics_with_ML_FMO}, as have photonic simulators \cite{Tang2024-FMO} and spectroscopic studies of excitonic structure and coherence \cite{quantum_coherences_2_FMO,exciton_structure_2024_FMO,quantum_signature_experimental_FMO,Thyrhaug2018}. The debate on the functional relevance of long-lived electronic coherence has increasingly placed these quantum effects within the broader interplay of electronic and vibrational dynamics \cite{Cao2020,Duan2017,Entanglment_in_FMO-2020,coherences_entanglement_review_experimental_2020FMO,dissipation_study_FMO,microscopi_simulation_ScienceAdv_2025_FMO}.

Dissipation can facilitate energy transfer by overcoming localization \cite{Plenio2008,Rebentrost2009}. A particularly instructive mechanism is the \emph{phonon antenna}: electronic couplings create collective electronic states (excitons), and matching their energy separation to a peak in the vibrational spectrum can promote relaxation between them \cite{antenna_Chin2012,delRey2013}. This spectral mechanism is supported by experiments on engineered light-harvesting networks \cite{antenna_Potocnik2018} and by evidence that resonant vibronic mixing (the hybridization of electronic and vibrational states) can redirect energy transfer in FMO \cite{antenna_Higgins2021}. Moreover, spatial correlations and collective vibrations can alter relaxation pathways through differential fluctuations, cooperativity and interference \cite{Sarovar2011,antenna_Tiwari2013,antenna_Li2021,antenna_So2026}.

Spectral matching identifies \emph{which} electronic transitions a vibrational environment can favor, but integrated capture efficiency does not reveal \emph{when} an environment helps or hinders transport; oscillatory population dynamics need not improve the final yield \cite{antenna_Sato2020}. A possible additional ingredient is environmental memory: vibrational fluctuations remain correlated over finite time delays, so that earlier system--bath interactions can influence subsequent electronic dynamics \cite{environment_memory_deVega2017,environment_memory_Ishizaki2009,environment_memory_Rebentrost2011,environment_memory_Cerrillo2014}. We therefore ask whether the phonon antenna principle can be extended from spectral to temporal selectivity: can a stationary, correlated bath autonomously generate distinct intervals of enhanced and suppressed capture, even when the local phonon spectra are held fixed and no time-dependent control is applied? To isolate this mechanism, we consider a minimal dissipative transport graph inspired by FMO, consisting of an initially excited donor, an acceptor with a continuously active capture channel, and interacting, damped phonon modes. We then distinguish the roles of resonance, collective phase dynamics and quantum correlations in the resulting temporal response.

We show that stationary phonon correlations can redistribute capture in time even in initially separable thermal reservoirs. An exact early-time variance penalty is followed by a finite-window response predicted from the environment and electronic dynamics. An explicit phonon graph distinguishes transient collective phase selection from the memory seen by the excitation. Finally, a controlled non-Gaussian preparation on the same graph isolates a phase-sensitive correction invisible to its linear two-point statistics. Together these results identify temporal selectivity as a transport-visible correlated-memory effect, rather than a generic consequence of synchronization or entanglement.

\textit{Stationary matched environments.---}In the surviving donor--acceptor manifold let $H_e=\epsilon\sigma_z/2+V\sigma_x$, with gap $\Omega=\sqrt{\epsilon^2+4V^2}$ and $\sigma_z=P_D-P_A$, where $P_D$ and $P_A$ are site projectors. We couple the excitation to the differential phonon force through $H_{\rm int}=\sigma_z(X_D-X_A)/2$; in angular-frequency units $B=\chi(X_D-X_A)/2$, where $\chi=0.18836516\,\mathrm{ps}^{-1}/\mathrm{cm}^{-1}$. In the initial symmetric thermal family the common force is independently coupled to the identity and does not influence this transport. For the detuned graph below, we explicitly use a differential-only interaction; removing a correlated common force from a general site-local model is not assumed.

Two damped thermal oscillator lines have frequencies $\omega_\pm=\omega_0\pm K$ and spectral matrices
\begin{equation}
M_\pm=\frac{G^2}{2}\begin{pmatrix}1&\pm c\\ \pm c&1\end{pmatrix},\qquad 0\le c\le1 .\label{eq:mat}
\end{equation}
Erasing only the cross terms matches both local spectra (the control denoted 0). The differential weights are $h_\pm^2=G^2(1\mp c)/4$ and $h_{0,\pm}^2=G^2/4$. For mode-specific linewidths $\lambda_\nu$, the Gaussian force correlation is
\begin{equation}
C_c(t)=\chi^2\sum_{\nu=\pm}h_\nu^2[(n_\nu+1)e^{-z_\nu t}+n_\nu e^{-z_\nu^*t}],\label{eq:corr}
\end{equation}
where $z_\nu=\lambda_\nu/2+i\chi\omega_\nu$, $n_\nu=[e^{\omega_\nu/(k_BT_b)}-1]^{-1}$ and $k_B=0.69503476\,\mathrm{cm}^{-1}/\mathrm{K}$. Initially the excitation occupies the donor, factorized from the centered equilibrium bath. Products of thermal normal modes remain separable after passive mode mixing; the Gaussian influence is fixed by the two-time force correlation \cite{Tamascelli2018}. The first family has equal linewidths; the physical graph extends this to unequal linewidths.

\begin{figure*}[t]
\centering\includegraphics[width=.98\textwidth]{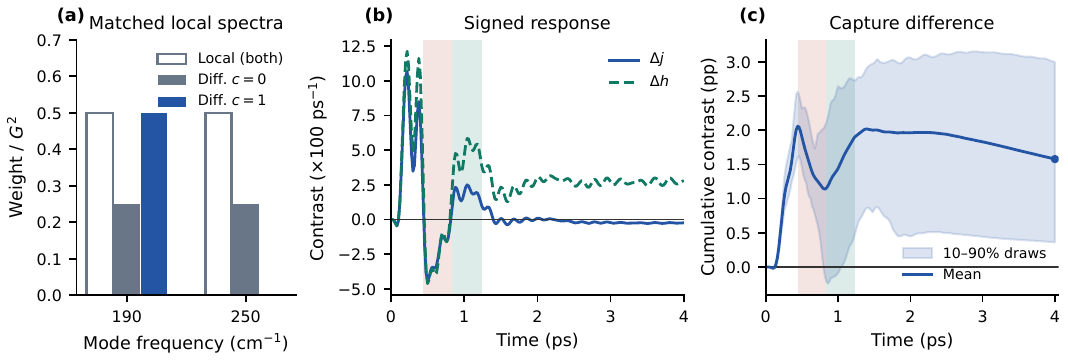}
\caption{\label{fig:thermal}Autonomous windows at the selected 300-K point ($\omega_0=220$, $K=30$, $G=40$, $\Omega=180$ in cm$^{-1}$; $\lambda=\kappa=1$ ps$^{-1}$). (a) Matched local spectra and redistributed differential weight. (b) Mean capture flux and ensemble hazard difference with unfavorable (red) and favorable (green) windows. (c) Mean cumulative capture contrast and pointwise 10th--90th percentiles over 24 paired disorder draws, not a confidence interval. Capture remains continuously active; pp denotes percentage points of initial excitation probability.}
\end{figure*}

\textit{Autonomous capture windows.---}For constant capture and recombination rates $\kappa,\gamma$, let $j=\kappa\Tr(P_A\rho)$, $p=\Tr\rho$, and $\eta(t)=\int_0^t j(u)\dd u$, using the unnormalized surviving electronic state. Relative to the local-spectrum-matched control, define
\begin{equation}
\Delta_W(t)=\int_t^{t+W}[j_c(u)-j_0(u)]\dd u .\label{eq:window}
\end{equation}
We require $|\Delta_W|\ge0.005$, a matching sign of the mean hazard contrast $j_c/p_c-j_0/p_0$, endpoint survival $\ge0.1$ in both trajectories, and numerical convergence. Bidirectional selectivity requires disjoint windows of both signs. The fixed width is $W=0.4$ ps, the starts range from 0.2 to 3.6 ps at 0.02-ps intervals, and the sink is never switched.

At $\Omega=180$, $\epsilon=120$, $G=40$, $K=30$ cm$^{-1}$, $\kappa=1$ and $\gamma=0.1$ ps$^{-1}$, a dense grid of temperatures, frequencies and equal linewidths yields 36 bidirectional cases among 147 converged comparisons. At the selected 300-K point the intervals $[0.44,0.84]$ and $[0.84,1.24]$ ps contribute $-1.34\pp$ and $+1.19\pp$, despite $+1.36\pp$ net at 4 ps. Across 24 fresh disorder draws, the same intervals give mean contrasts $-0.90\pp$ and $+0.75\pp$ (15 draws with both signs). A trimer extension retains both signs but reverses the final advantage (Supplemental Material, SM). Hence temporal selectivity is distinct from maximizing net capture.

\textit{Finite-window memory criterion.---}Expanding about the factorized initial state, with $v=\chi V$, gives
\begin{equation}
\eta_c(t)-\eta_0(t)=-\frac{\kappa v^2}{15}[C_c(0)-C_0(0)]t^5+O(t^6).\label{eq:short}
\end{equation}
Here $C_c(0)-C_0(0)=\chi^2G^2c(n_--n_+)/2>0$ for $c,K,T_b>0$: more differential weight lies on the thermally more occupied lower line. The leading variance penalty is independent of linewidth and does not guarantee a later positive interval. It was checked by independent generator derivatives in 12 configurations (SM).

Finite windows depend on the dressed, frequency-dependent electronic response. With $\mathcal L_e\rho=-i\chi[H_e,\rho]-\{\kappa P_A+\gamma I,\rho\}/2$, define $\mathcal R_c(s)=[sI-\mathcal L_e-\Sigma_c(s)]^{-1}$, where eliminating the auxiliary degrees of freedom of a finite hierarchy of equations of motion (HEOM) yields the memory self-energy $\Sigma_c$ \cite{Burghardt2012,Tanimura2020}. The resolvent identity gives
\begin{align}
\widetilde g_W(s)&=\frac{1-e^{-sW}}s\kappa\langle\!\langle P_A|\mathcal R_c(s)\nonumber\\
&\quad\times[\Sigma_c(s)-\Sigma_0(s)]\mathcal R_0(s)|P_D\rangle\!\rangle,\label{eq:response}
\end{align}
with $g_W(t+W)=\Delta_W(t)$ and the vectorized trace pairing indicated by double brackets. Both pole phases and residues enter, together with the electronic response and the window filter. To predict existence rather than net gain we define the bottleneck
\begin{equation}
\mathcal B_W=\max_{I_+,I_-}\min\{\Delta_W(t_+),-\Delta_W(t_-)\},\label{eq:score}
\end{equation}
where the intervals are disjoint and meet the survival and hazard criteria, and the score is zero in the absence of an eligible pair. We predict both signs when $\mathcal B_W\ge0.005$ using the physical root of a four-tier hierarchy (D4), without the converged target trajectory.

On 96 new equal-linewidth conditions with frozen predictions, D4 identifies all 30 bidirectional cases, with five false positives (96.2\% balanced accuracy); D2 gives 89.2\%. Calibrated detuning/linewidth and damping/capture baselines give 53.5\% and 65.8\%, and a secular Markov approximation 51.7\% (SM). The conditional D4 mean start-time errors are 61/39 fs for positive/negative windows, on a 20-fs grid. These are within-model predictions, not a witness of non-Markovianity, nor a claim that resonance is irrelevant.

\begin{figure*}[t]
\centering\includegraphics[width=\textwidth]{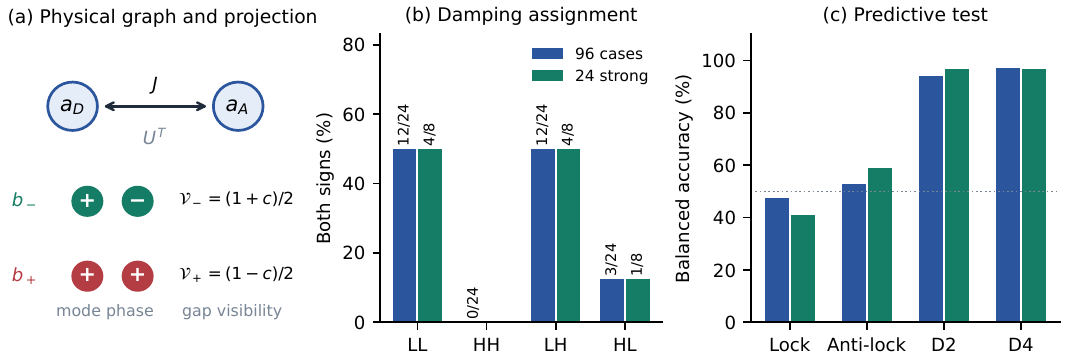}
\caption{\label{fig:graph}(a) Passive physical graph, collective-mode phase and projection on the differential force. (b) Bidirectional counts for the primary graph design (24 geometries, four damping assignments) and separate strong-lock challenge (8 geometries, three assignments). First letter denotes the lower line: L (slow), H (fast); LH selects an antiphase-like mode and HL an in-phase-like mode. HH is not sampled in the challenge. (c) Balanced accuracies of phase-lockability, antiphase-lockability, and graph-projected two-/four-tier memory predictions. Thresholds are fixed before each reference campaign.}
\end{figure*}

\textit{Graph projection versus synchronization.---}To give the spectral poles a microscopic oscillator realization, take a passive two-node graph with frequency matrix $H_b=\omega_0 I+\delta\sigma_z/2+J\sigma_x=U\operatorname{diag}(\omega_-,\omega_+)U^T$, where $J>0$, $K=\sqrt{J^2+\delta^2/4}$, $c=J/K$ and $U$ is real orthogonal. Its normal modes $b=U^Ta$ have thermal Lindblad damping $\lambda_\nu$. The damping and frequency matrices commute. Mode spectral matrices are $G^2u_\nu u_\nu^T$ instead of Eq.~(\ref{eq:mat}), and the local diagonals change with geometry. However erasing the off-diagonal entries \emph{within each graph cell} again gives exactly matched local spectra and exactly the same projected weights $h_\pm^2$. The new control therefore changes cross terms without changing local spectra for each comparison. The gap visibility is
\begin{equation}
\mathcal V_\pm=\frac{(u_{D,\pm}-u_{A,\pm})^2}{2}=\frac{1\mp c}{2}.\label{eq:visibility}
\end{equation}
A perfectly symmetric mode is dark to the differential force even if phase locked. This is the physical link between collective phase and the poles and residues in Eq.~(\ref{eq:response}).

The free thermal bath has zero mean. To characterize phase selection without claiming a nonzero equilibrium mean oscillation, consider the response $F(t)=U\operatorname{diag}(e^{-z_-t},e^{-z_+t})U^T$ to hypothetical local impulses, which are \emph{not} applied during transport. In terms of $Q=FF^\dagger$,
\begin{equation}
S(t)=\frac{2\Re Q_{DA}}{\Tr Q}=c\tanh[(\lambda_--\lambda_+)t/2].\label{eq:lock}
\end{equation}
Unequal damping selects the slow collective phase ($\pi$ for the lower mode, 0 for the upper mode); equal damping gives no dissipative phase selection, despite coherent exchange. This distinction is related to synchronization in damped oscillator systems \cite{Mari2013,Henriet2019}. Let $r_0=\max_i|u_{i,f}/u_{i,s}|$ for fast and slow modes. The fast contribution to each coordinate after either local impulse is bounded relative to the slow one by $r_0^2e^{-|\lambda_f-\lambda_s|t/2}$. Its $1/4$ bound gives $t_\ell=2\log(4r_0^2)/|\lambda_f-\lambda_s|$ and a relative phase error below $29^\circ$. We require also $c\ge0.8$, $t_\ell+W\le4$ ps, and at least 0.1 residual power for either impulse at $t_\ell+W$. This conservative operational phase-lockability criterion is not a strict instantaneous frequency criterion (SM).

Across 96 graph conditions (24 geometries paired across LL, HH, LH, HL) and 24 further strong-lock conditions (8 new geometries), the four-tier graph response gives 27/27 and 9/9 true positives with four and one false positives, respectively (97.1\% and 96.7\% balanced accuracy). All reference labels converge at 12--16 tiers. Phase-lockability alone gives 47.6\% and 41.1\% [Fig.~\ref{fig:graph}]. Only 3/14 and 5/16 lockable conditions have both signs, whereas 24/82 and 4/8 nonlockable conditions do. Equal slow damping yields both signs in 12/24 and 4/8 cases despite lack of phase selection. Swapping the assignment of the same two rates to the same graph poles gives LH 12/24 and 4/8, versus HL 3/24 and 1/8; line-specific broadening changes between these cells. In fixed spectral-deletion interventions that keep every local spectrum intact, the slow-line cross term alone recovers only three of five full-positive cases in the strong-lock subset. Thus a surviving visible mode can contribute, but the full time-dependent memory need not reduce to one pole. Excitation-induced phonon mean dynamics (SM) likewise do not separate the two window signs. The phase-locking hypothesis is neither necessary nor sufficient under the stated criterion.

\begin{figure*}[t]
\centering\includegraphics[width=.95\textwidth]{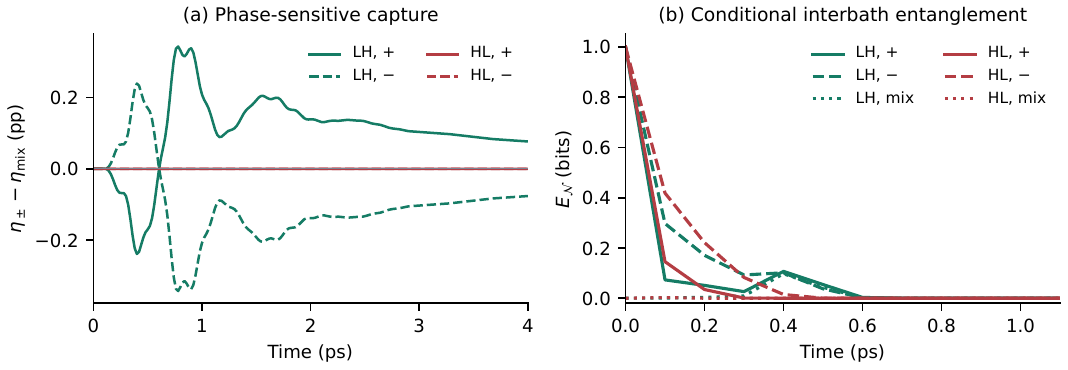}
\caption{\label{fig:qgraph}Nonstationary matched preparations on the same damped graph (strong\_00 geometry, $c=0.951$, $T_b=201$ K). LH and HL exchange the slow and fast rates (1.39 and 39.32 ps$^{-1}$). (a) Exact opposite capture corrections relative to the incoherent mixture for the two phase states. (b) Survival-conditioned site-partition logarithmic negativity; both entangled preparations start at one bit. Equal damping and cutoff checks in SM. Tiny late-time negativity is not resolved at the adopted cutoffs. The quantum control is separate from the stationary-window classifier.}
\end{figure*}

\textit{Quantum coherence beyond stationary memory.---}Gaussian force identifiability means that electronic capture alone cannot certify bath entanglement. To test a distinct quantum contribution without changing the new graph, we use the first strong-lock geometry and prepare physical bath states $|\psi_\pm\rangle=(|2,0\rangle\pm|0,2\rangle)/\sqrt2$ and their equal incoherent mixture. These deliberately nonstationary preparations have identical first and second moments of the free linear coordinates (including unequal-time two-point functions under the same Gaussian bath dynamics), and identical local initial density operators. Both pure states have initial logarithmic negativity $E_{\mathcal N}=1$ bit \cite{Vidal2002}. Their higher-order correlations differ, so a Gaussian two-point response is not a complete description \cite{Norris2016}. By linearity, if $\eta_\pm$ and $\eta_{\rm mix}$ are capture probabilities, $\eta_+-\eta_{\rm mix}=-(\eta_--\eta_{\rm mix})$ exactly; the first allowed interaction order is $G^4$ (SM). This comparison tests phase-sensitive coherence, not an entanglement monotone as a transport resource.

On the equal-slow and antiphase-selected cells, explicit Fock-space propagation gives peak absolute cumulative corrections of 0.341 and 0.344 pp, respectively, and maximum 0.4-ps absolute corrections of 0.548 and 0.572 pp. About 94\% of their integrated absolute flux activity cancels by 4 ps. When the nearly symmetric mode is slow (HL), the peak cumulative correction is 0.000270 pp (adjacent-cutoff change at most 0.000037 pp at $N=12$), over three orders of magnitude smaller. Initial entanglement is unchanged, and early conditional negativity in HL can even exceed LH [Fig.~\ref{fig:qgraph}]. Finite-cutoff convergence is documented in SM; no exact zero or resolved tiny late-time negativity is inferred. This same-graph result and the earlier separate undamped preparation control illustrate why entanglement alone is not a predictor of the size or sign of transport corrections. They do not imply that dynamical entanglement is absent in the thermal case.

\textit{Discussion and conclusion.---}Our results suggest an extension of the phonon antenna principle \cite{antenna_Chin2012,delRey2013} from spectral to temporal selectivity: stationary, correlated phonons can select when capture is enhanced or suppressed relative to a local-spectrum-matched control. This is not a mechanism independent of spectral structure: cross correlations redistribute differential-force spectral weight, while collective-mode frequencies, lifetimes and coupling visibility shape the memory seen by the excitation. 
Importantly, the environment unravels a major role by acting as a temporal selector under a continuously active sink. The graph determines collective poles, their damping determines persistence, and projection determines which fluctuations enter the electronic gap memory. Overall, the entanglement is a copartner inside a more complex dynamics. The initial variance penalty and finite-window memory response explain why a favorable final yield can conceal unfavorable intervals.
The $t^5$ suppression and finite-window response explain why a net gain can conceal unfavorable intervals. Phase locking is neither necessary nor sufficient in the regimes studied; interestingly, initial bath entanglement is not necessary, while higher-order quantum coherence provides phase-sensitive, regime-dependent corrections.

This interpretation suggests a potential test in engineered light-harvesting systems \cite{antenna_Potocnik2018,antenna_So2026}: vary spatial correlations at fixed local spectra, or reassign collective-mode damping at fixed frequencies, and measure time-resolved capture against the corresponding matched controls. Our study exploited a minimal FMO-inspired graph, so the biological relevance of such windows remains an open experimental question. Lastly, we stressed that in this context, autonomy means unmodulated evolution after excitation, not directed transport at equilibrium. In the end, the resulting memory criterion predicts the timing and sign of transport modulation, complementing resonance-based spectral selection without equating temporal selectivity with maximum integrated yield.

\textit{Data and code availability.---}Data and code will be available soon on GitHub. The authors used OpenAI 6.2 Sol High to draft under continuous, step-by-step user guidance and validation, with the exception of the bibliography.  All scripts were reviewed and tested, hypotheses checked, and independently verified before use in the reported analysis. 
A GitHub repository with full code explanation will be provided for future third-party controls.

\ifapsclass\else\bibliographystyle{unsrt}\fi
\bibliography{bibliography}
\end{document}